%% file: one-column.tex
\documentclass[letterpaper,onecolumn,journal]{IEEEtran}
\usepackage{amsmath,amssymb}
\usepackage{graphicx}
\usepackage{cite}
\usepackage[hidelinks]{hyperref}
\hypersetup{pdftitle={The Price of Privacy over Gaussian Multiple-Access Channels},
  pdfauthor={Or Elimelech and Asaf Cohen}}
\newcommand{\C}{\mathsf{C}}
\newcommand{\pir}{C_{\mathrm{PIR}}}
\newcommand{\miso}{C_{\mathrm{MISO}}}
\newcommand{\lat}{R_{\mathrm{lat}}}
\newcommand{\E}{\mathbb{E}}
\newcommand{\W}{\mathbf{W}}
\newcommand{\norm}[1]{\lVert#1\rVert}
\newcommand{\given}{\,\vert\,}
\newtheorem{theorem}{Theorem}
\newtheorem{corollary}{Corollary}
\begin{document}
\title{The Price of Privacy over\\Gaussian Multiple-Access Channels}
\author{Or Elimelech and Asaf Cohen}
\maketitle
\input{1-Abstract}
\input{2-Introduction}
\input{3-Model-and-results}
\input{4-Converse}
\input{5-Privacy-loss}
\input{6-Appendix}
\section*{Acknowledgment}
The authors used OpenAI's ChatGPT and Codex to draft and revise the manuscript and
check the literature and proofs.
\bibliographystyle{IEEEtran}
\bibliography{References}
\end{document}

%% file: 1-Abstract.tex
\begin{abstract}
Two databases that store the same library can transmit a requested file coherently when both know its index.
Can they retain the full rate while hiding the index from each database?
We study one-round private information retrieval over a real Gaussian multiple-access channel with unit gains and equal power constraints.
We prove that privacy strictly reduces the retrieval capacity for every positive power and every library of at least two independent files.
The proof gives the receiver a noisy copy of one transmission.
Privacy limits how much this copy can reveal about the requested file, while subtracting it from the channel output removes one transmitter.
We optimize the variance of the genie noise and its covariance with the channel noise and derive a simpler closed-form bound that is asymptotically optimal within this family at high power.
Together with an existing lattice scheme, the converse shows that the loss converges to one bit per real channel use as the number of files and the signal-to-noise ratio jointly tend to infinity.
\end{abstract}

%% file: 2-Introduction.tex
\section{Introduction}
\IEEEPARstart{I}{n} private information retrieval (PIR), a user retrieves one file from replicated databases while hiding its index from each database~\cite{chor}.
When the user receives the answers separately, the capacity of two noncolluding databases with $M$ files is
$(1+1/2+\cdots+1/2^{M-1})^{-1}$ desired bits per downloaded bit~\cite{sun}.
A multiple-access channel (MAC) changes what the user pays for.
Both databases transmit in the same channel use, and the channel itself can combine their answers.
For instance, on a noisy binary additive MAC, the databases can mask their answers so that the masks cancel in the modulo-two sum.
PIR then achieves the full capacity available with a public demand~\cite[Th.~3]{banawan}.

Can privacy also be free when the channel adds real signals?
Shmuel and Cohen~\cite{shmuel,correction} exploited compute-and-forward~\cite{nazer} to retrieve a file over a Gaussian MAC.
Elimelech and Cohen~\cite{isit,ec} developed joint retrieval and channel codes for fading channels and studied the gap to the rate with public demand.
These comparisons use the capacity with public demand as an upper bound on the PIR capacity.
Since this bound follows by dropping the privacy constraint, it leaves open whether a better private scheme could attain the full multiple-input single-output (MISO) capacity.
To our knowledge, no prior converse rules out this possibility for the two-database Gaussian MAC with unit gains.
We prove that privacy strictly reduces capacity for every power $P>0$ and every number of files $M\ge2$, and we give an explicit lower bound on the resulting rate loss.

The difficulty is that privacy constrains each database separately, whereas the receiver sees only their sum.
Indeed, both databases could ignore the queries and transmit the same codeword for the entire library.
This perfectly private scheme attains full coherent signal power, yet the requested file accounts for just $1/M$ of the decoded information.
A received-power bound alone therefore misses the cost of privacy.
We give the receiver a noisy copy of one answer, apply privacy to that answer in isolation, and bound the information remaining in the sum.
This yields a strict converse and, together with known achievability, the exact asymptotic price of privacy.

%% file: 3-Model-and-results.tex
\section{System Model and Main Result}
Two noncolluding databases store the same $M\ge2$ independent files $\W=(W_1,\ldots,W_M)$, each uniform on $\mathbb F_p^L$ for a prime $p$.
The demand $\theta$ is uniform on $[M]=\{1,\ldots,M\}$ and independent of $\W$.
The user draws a seed $B$ independently of $(\theta,\W)$ and sets $D=(\theta,B)$.
In one round, database $j\in\{1,2\}$ receives $Q_j=q_j(D)$ and transmits $X_j=f_j(\W,Q_j)\in\mathbb R^n$ with $\E\norm{X_j}^2\le nP$.
The channel has fixed unit gains and output $Y=X_1+X_2+Z$, where $Z\sim\mathcal N(0,I_n)$ is independent of $(\W,D)$.
Privacy requires
\begin{equation}\label{eq:privacy}
 I(\theta;\W,Q_j,X_j)=0,\qquad j=1,2.
\end{equation}
The joint law of the queries may depend on $\theta$.
We impose no secrecy constraint on the other files at the user.
The user estimates $W_\theta$ from $(Y,D)$ with error probability $P_{e,n}$.
We count only downlink channel uses and write $R_n=L\log_2 p/n$ bits per real channel use.
At fixed $(P,M)$, $\pir(P,M)$ is the supremum of $\liminf_{n\to\infty}R_n$ over sequences satisfying~\eqref{eq:privacy} and the power constraints with $P_{e,n}\to0$.
Both $L$ and $p$ may vary with $n$.

Write $\C(u)=\tfrac12\log_2(1+u)$.
If the demand is public, both databases can use the same power-$P$ codeword for $W_\theta$ without communicating.
This attains the largest possible received signal power since $\E\norm{X_1+X_2}^2\le4nP$.
The common-message multiple-input single-output (MISO) capacity and the price of privacy are thus
\begin{equation}\label{eq:benchmark}
 \miso(P)=\C(4P),\qquad \Delta(P,M)=\miso(P)-\pir(P,M).
\end{equation}
\begin{theorem}\label{thm:main}
For every $P>0$ and integer $M\ge2$,
\begin{equation}\label{eq:main}
 \pir(P,M)\le U(P,M)\triangleq
 \frac{M-1}{M}\,\C\!\left(\frac{M+1}{M}P\right)
 +\frac1M\,\C\!\left(\frac{(M+1)^2}{M}P\right).
\end{equation}
In particular,
\begin{equation}\label{eq:strict}
 \Delta(P,M)>\left(1-\frac1M\right)\big[\C(4P)-\C(2P)\big]>0.
\end{equation}
\end{theorem}
The independent-message sum capacity $\C(2P)$ serves as a reference in~\eqref{eq:strict}.
The databases share the files, so their inputs can be correlated.
With two files, privacy costs more than half the rate gain from doubling the received power from $2P$ to $4P$.

%% file: 4-Converse.tex
\section{A Genie-Aided Converse}\label{sec:converse}
\subsection{Why give the receiver a noisy answer?}
Revealing $X_1$ would let the receiver subtract it and leave only $X_2+Z$.
But a noiseless real vector can encode the entire library under a power constraint, so the revelation itself could make the converse useless.
A noisy copy still cancels $X_1$ while limiting the information supplied by the genie.
As in Gaussian interference-channel converses~\cite{annapureddy}, we allow the genie noise to be correlated with the channel noise.

Let $E\sim\mathcal N(0,I_n)$ be independent of $(\W,D,Z)$.
For $c\in\mathbb R$ and $v>c^2$, give the user
\begin{equation}\label{eq:genie}
 T=X_1+G,\qquad G=cZ+\sqrt{v-c^2}\,E,\qquad Y-T=X_2+Z-G.
\end{equation}
The parameter $v=\E\norm{G}^2/n$ sets the noise power of the copy.
The coefficient $c=\operatorname{Cov}(G_i,Z_i)$ sets its covariance with the channel noise, so the correlation coefficient is $c/\sqrt v$.
The independent component supplies the remaining variance $v-c^2$.
This construction realizes every nonsingular zero-mean jointly Gaussian pair with these moments and independent coordinate pairs.

At fixed $c$, increasing $v$ makes the copy less informative but adds noise to the difference $Y-T$.
At fixed $v$, positive $c$ partially cancels that noise since $\operatorname{Var}(Z_i-G_i)=1+v-2c$.
At the same time, knowing $G_i$ makes $Z_i$ more predictable, reducing $\operatorname{Var}(Z_i\given G_i)$ to $1-c^2/v$.
Starting from $c=0$, the first variance decreases linearly in $c$ and the second only quadratically.
This is why a small positive covariance tightens the bound derived below.
As $c$ approaches $\sqrt v$, the conditional variance vanishes and the bound deteriorates.

\subsection{Separating the two information contributions}
The original decoder can ignore $T$. Thus Fano's inequality gives
\[
 H(W_\theta\given Y,T,D)\le H(W_\theta\given\widehat W_\theta)
 \le 1+P_{e,n}\log_2(p^L)=1+P_{e,n}nR_n.
\]
Since $H(W_\theta\given D)=nR_n$, subtracting this upper bound and applying the chain rule yields
\begin{equation}\label{eq:split}
 (1-P_{e,n})nR_n-1
 \le I(W_\theta;T,Y\given D)
 =\underbrace{I(W_\theta;T\given D)}_{I_1}
 +\underbrace{I(W_\theta;Y\given T,D)}_{I_2}.
\end{equation}
The order matters. The first term concerns just one database, to which~\eqref{eq:privacy} applies.
The second measures what the channel adds once the receiver knows $T$.

\emph{Information in the copy.}
Fix $m\in[M]$. Given $D=d$, the pair $(\W,T)$ has the law of $(\W,f_1(\W,q_1(d))+G)$ because $(\W,G)$ is independent of $D$.
Consequently the conditional law depends on $d$ only through $q_1(d)$, giving the Markov chain
\[
 \underbrace{(\theta,B)}_{D}\longrightarrow Q_1\longrightarrow(\W,T),\qquad
 P_{\W,T\mid Q_1,D}=P_{\W,T\mid Q_1}.
\]
It follows that
\[
 I(W_m;T\given B,\theta=m)
 =I(W_m;T\given Q_1,\theta=m)
 =I(W_m;T\given Q_1).
\]
For the first equality, averaging over seeds that produce the same query leaves the conditional law unchanged.
For the second, privacy and the independence of $G$ imply that $(\W,Q_1,T)$ has the same law for every demand.
Averaging over $\theta$ now gives
\begin{equation}\label{eq:share}
 I_1=\frac1M\sum_{m=1}^M I(W_m;T\given Q_1)
 \le \frac1M I(\W;T\given Q_1)
 \le \frac nM\,\C(P/v).
\end{equation}
Indeed, file independence gives $H(\W\given Q_1)=\sum_m H(W_m\given Q_1)$, while
$H(\W\given T,Q_1)\le\sum_m H(W_m\given T,Q_1)$ by subadditivity.
For the last step, $h(T\given\W,Q_1)=h(G)$ and $\E\norm T^2\le n(P+v)$, so Gaussian maximal entropy gives
$h(T\given Q_1)-h(G)\le n\C(P/v)$.
The factor $1/M$ arises because the same joint law governs all $M$ terms in the sum. Individual files need not contribute equally.

\emph{Information remaining in the sum.}
Subtracting the known $T$ preserves the first conditional entropy below.
In the second, revealing the entire library can only decrease the entropy.
Hence
\begin{align}
 I_2&=h(Y-T\given T,D)-h(Y\given W_\theta,T,D)\notag\\
 &\le h(X_2+Z-G)-h(Y\given\W,T,D)\notag\\
 &=h(X_2+Z-G)-h(Z\given G)
 \le\frac n2\log_2\frac{1+P+v-2c}{1-c^2/v}.\label{eq:residual}
\end{align}
Here $(\W,D)$ fixes both inputs, and $T$ then reveals $G=T-X_1$.
The noise pair is independent of $(\W,D)$.
The final bound follows from $\E\norm{X_2+Z-G}^2\le n(P+1+v-2c)$ and the conditional Gaussian variance $1-c^2/v$.

\subsection{Proof of Theorem~\ref{thm:main}}
Dividing~\eqref{eq:split} by $n$ and using~\eqref{eq:share} and~\eqref{eq:residual} gives $(1-P_{e,n})R_n\le 1/n+F_{P,M}(c,v)$.
Taking $n\to\infty$ along any reliable sequence and then the supremum yields
\begin{equation}\label{eq:family}
 \pir(P,M)\le F_{P,M}(c,v)
 \triangleq \frac1M\C(P/v)+\frac12\log_2\frac{1+P+v-2c}{1-c^2/v},
 \qquad v>c^2.
\end{equation}
The appendix shows that the choice
\begin{equation}\label{eq:pair}
 c_0=\frac1{M+1},\qquad v_0=\frac PM+\frac1{M+1}
\end{equation}
minimizes the bound over $c$ at this $v_0$ and is asymptotically optimal within~\eqref{eq:family} at high power for fixed $M$.
It also gives a closed form at every power. Indeed, $v_0>c_0^2$ and
\[
 \frac{1+P+v_0-2c_0}{1-c_0^2/v_0}=\frac{v_0}{c_0}=1+\frac{M+1}{M}P,\qquad
 \left(1+\frac P{v_0}\right)\frac{v_0}{c_0}=\frac{v_0+P}{c_0}=1+\frac{(M+1)^2}{M}P.
\]
Consequently,
\[
 F_{P,M}(c_0,v_0)=\frac{1}{2M}\log_2
 \left[\left(\frac{v_0}{c_0}\right)^{M-1}\frac{v_0+P}{c_0}\right]=U(P,M),
\]
which proves~\eqref{eq:main}.

To prove~\eqref{eq:strict}, put $a=(M+1)P/M$ and $b=(M+1)^2P/M$.
Then $a<2P<4P<b$ and $(M-1)a+b=(M-1)2P+4P$.
Let $\ell$ be the line through $(a,\C(a))$ and $(b,\C(b))$.
By affinity of $\ell$ and strict concavity of $\C$,
\[
 M U(P,M)=(M-1)\ell(2P)+\ell(4P)<(M-1)\C(2P)+\C(4P).
\]
Subtracting the resulting bound on $\pir(P,M)$ from $\C(4P)$ proves~\eqref{eq:strict}.\hfill\IEEEQED

%% file: 5-Privacy-loss.tex
\section{The One-Bit Limit}
\begin{corollary}\label{cor:one}
As $P$ and $M$ jointly tend to infinity, along any sequence,
\begin{equation}\label{eq:onebit}
 \pir(P,M)=\C(P)+o(1),\qquad
 \Delta(P,M)\longrightarrow 1\quad\text{bit per real channel use}.
\end{equation}
\end{corollary}
\begin{IEEEproof}
Rewrite the right-hand side of~\eqref{eq:main} using~\eqref{eq:pair} as
$U(P,M)=\C((1+1/M)P)+\C(P/v_0)/M$.
Because $P/v_0\le M$ and $P/(1+P)\le1$,
\begin{equation}\label{eq:uniform}
 0\le U(P,M)-\C(P)
 \le \underbrace{\C(1/M)+\frac{\C(M)}{M}}_{\varepsilon_M}
 \longrightarrow 0
\end{equation}
uniformly in $P$.
For the reverse bound, the lattice scheme in~\cite{correction,ec} with one database per group and unit gains achieves
$\lat(P)=\tfrac12\max\{0,\log_2(P+\tfrac12)\}$ for every $M$.
The user can include the independent dithers in the queries.
For $P\ge1/2$, $\C(P)-\lat(P)=\tfrac12\log_2((P+1)/(P+1/2))\to0$.
The claim follows by squeezing $\pir(P,M)$ between $\lat(P)$ and $U(P,M)$ and using
$\C(4P)-\C(P)=\tfrac12\log_2((1+4P)/(1+P))\to1$.
\end{IEEEproof}

The two terms in~\eqref{eq:split} explain the limit.
With~\eqref{eq:pair}, the copy contributes at most $\C(M)/M$ bits per use about the requested file.
After subtraction the only remaining signal is $X_2$, and the bound on $I_2/n$ approaches $\C(P)$ as $M$ grows.
The public-demand benchmark has four times this single-transmitter signal power.
Both limits matter. At fixed $P$,~\eqref{eq:uniform} alone does not establish that the capacity tends to $\C(P)$.

\emph{A comparison for small libraries.}
The signed queries of~\cite[Sec.~VII]{ec} also work with an ordinary Gaussian channel code $x(w)$ of average power $P$.
Choose $Q_1$ uniformly on $\{-1,1\}^M$ and negate every entry except $\theta$ to form $Q_2$.
Each query is uniform for every demand, hence private.
Database $j$ sends $X_j=M^{-1/2}\sum_m Q_{j,m}x(W_m)$.
Averaging over the signs cancels all cross terms in $\E\norm{X_j}^2$, so the power constraint holds.
Since $Y=2Q_{1,\theta}x(W_\theta)/\sqrt M+Z$ and the user knows the sign, this gives an achievable rate $\C(4P/M)$.

\clearpage
\section{Numerical Results and Discussion}
\begin{figure}[!ht]
 \centering
 \begin{minipage}[t]{.485\linewidth}\centering
 \includegraphics[width=.97\linewidth]{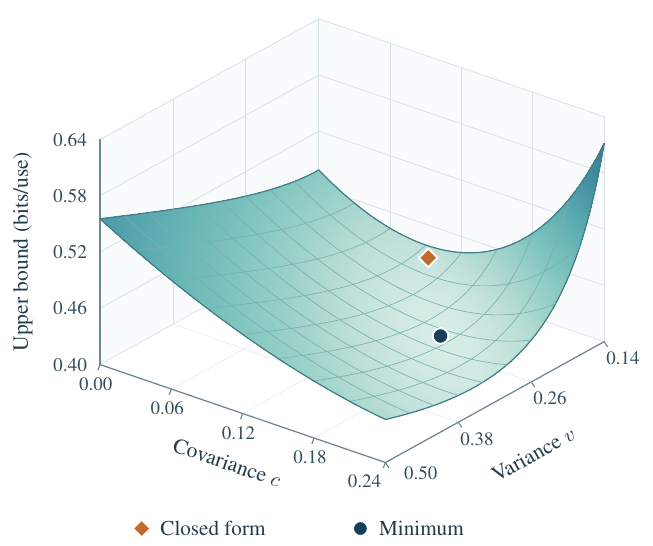}\\[-1pt]
 \footnotesize (a) Genie bound $F_{P,M}(c,v)$ at $P=0.5$, $M=9$.
 \end{minipage}\hfill
 \begin{minipage}[t]{.485\linewidth}\centering
 \includegraphics[width=.97\linewidth]{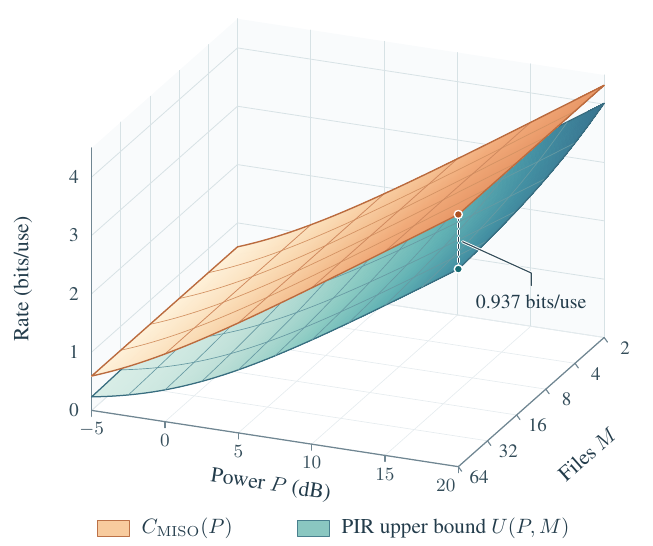}\\[-1pt]
 \footnotesize (b) Public capacity and the PIR upper bound.
 \end{minipage}
 \caption{Rates in bits per real channel use. (a) The diamond marks~\eqref{eq:pair}, giving $0.4340$. The circle marks the minimum $0.4237$ at $(c_*,v_*)\simeq(0.1706,0.2735)$. The displayed window lies inside $v>c^2$. (b) The upper surface is $\miso(P)$ and the lower one is $U(P,M)$ from~\eqref{eq:main}. Their vertical separation lower-bounds the privacy loss. The surfaces connect integer file counts from $2$ to $64$ on a logarithmic axis. Power is shown as $10\log_{10}P$.}
 \label{fig:bounds}
\end{figure}

Figure~\ref{fig:bounds}(a) shows how the two noise parameters affect the converse.
At $P=0.5$, $M=9$ and the variance $v_0$ in~\eqref{eq:pair}, changing the covariance from zero to $c_0$ lowers the bound from $0.4790$ to $0.4340$ bit per use.
Joint optimization gives a further reduction of $0.0104$ bit per use.
Figure~\ref{fig:bounds}(b) compares $U(P,M)$ with the public-demand capacity $\miso(P)$.
At $M=64$ and $P=100$ ($20$~dB), the vertical separation $\C(4P)-U(P,M)$ is approximately $0.937$ bit per use.

\begin{figure}[!ht]
 \centering
 \includegraphics[width=.77\linewidth]{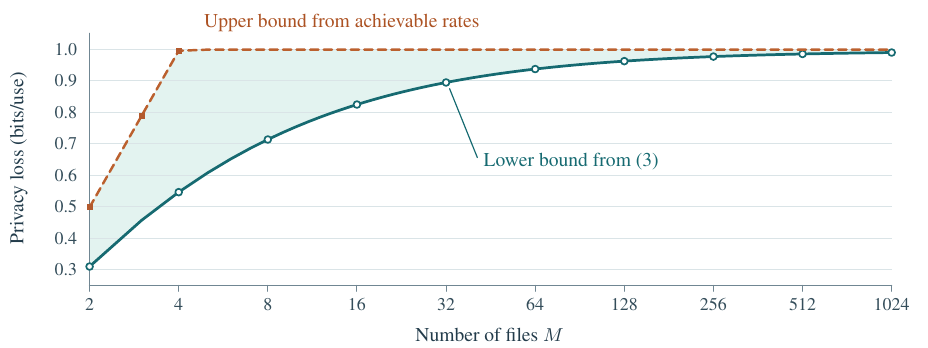}
 \caption{Bounds on $\Delta(P,M)$ at $P=100$ ($20$~dB). The shaded region contains the true loss. The solid curve follows from~\eqref{eq:main}. The dashed curve uses the better of the two rates in~\eqref{eq:bracket}. Lines connect integer file counts.}
 \label{fig:loss}
\end{figure}

To see the cost of privacy directly, Fig.~\ref{fig:loss} plots both sides of
\begin{equation}\label{eq:bracket}
 \C(4P)-U(P,M)\ \le\ \Delta(P,M)\ \le\ \C(4P)-\max\{\lat(P),\C(4P/M)\}.
\end{equation}
At $20$~dB, the signed queries give the higher rate for $M\le4$, and the lattice scheme gives the higher rate for $M\ge5$.
Rounding the endpoints outward, the loss lies in $[0.309,0.499]$ bit per use for two files and in $[0.989,0.999]$ for $1024$ files.

For fixed $M$, taking $P\to\infty$ in~\eqref{eq:bracket} gives
\[
 1-\varepsilon_M\le\liminf_{P\to\infty}\Delta(P,M)
 \le\limsup_{P\to\infty}\Delta(P,M)\le\min\left\{1,\tfrac12\log_2 M\right\},
\]
since $P/v_0\to M$ and $\C((1+1/M)P)-\C(P)\to\C(1/M)$.
The exact high-power loss for a fixed finite library remains open.

%% file: 6-Appendix.tex
\clearpage
\appendix[Optimization of the Gaussian Genie]\label{app:opt}
We minimize~\eqref{eq:family} for fixed $P>0$ and $M\ge2$.
To see how to choose the covariance at a given $v$, let $A=1+P+v$ and differentiate the ratio inside the logarithm,
\[
 \frac{\partial}{\partial c}\frac{A-2c}{1-c^2/v}
 =\frac{2(Ac-c^2-v)}{v(1-c^2/v)^2}.
\]
The stationarity equation is $v=c+Pc/(1-c)$.
To describe the solution in $(0,1)$, set $t=c/(1-c)$. This gives
\[
 v(t)=Pt+\frac{t}{1+t},\qquad c(t)=\frac{t}{1+t},\qquad r(t)=1+P(1+t),\qquad t>0.
\]
The map $t\mapsto v(t)$ increases continuously from zero to infinity. Moreover, $v(t)=r(t)c(t)$ and $1+P+v(t)=r(t)+c(t)$.
Fix $v=v(t)$ and complete the square to obtain
\begin{equation}\label{eq:square}
 \frac{1+P+v-2c}{1-c^2/v}
 =r(t)\left(1+\frac{(c-c(t))^2}{v-c^2}\right).
\end{equation}
Since $0<c(t)<1$ and $v>c(t)$, the unique minimizing covariance $c=c(t)$ is feasible.
This step covers all $|c|<\sqrt v$, including negative values.

It remains to minimize $f(t)=F_{P,M}(c(t),v(t))$.
Using~\eqref{eq:square} and $r(t)(1+P/v(t))=1+P(1+t)^2/t$ gives
\begin{equation}\label{eq:envelope}
 f(t)=\frac{M-1}{M}\,\C\big(P(1+t)\big)+\frac1M\,\C\!\left(\frac{P(1+t)^2}{t}\right).
\end{equation}
In particular, $t_0=1/M$ yields~\eqref{eq:pair} and $f(t_0)=U(P,M)$.
Differentiating both terms,
\begin{align*}
 \frac{2M\ln 2}{P} f'(t)
 &=\frac{M-1}{1+P(1+t)}+\frac{1-t^{-2}}{1+P(1+t)^2/t}\\
 &=\frac{Mt^2-1+P(1+t)^2(Mt-1)}
 {t^2[1+P(1+t)][1+P(1+t)^2/t]}.
\end{align*}
The numerator is negative for $0<t\le1/M$ and positive for $t\ge1/\sqrt M$.
Between these endpoints, $Mt^2-1$ and $(1+t)^2(Mt-1)$ are both strictly increasing.
Thus $f$ decreases and then increases, with a unique global minimum at the root
\begin{equation}\label{eq:root}
 Mt_*^2-1+P(1+t_*)^2(Mt_*-1)=0,\qquad
 \frac1M<t_*<\frac1{\sqrt M}.
\end{equation}
The optimal parameters are $(c_*,v_*)=(c(t_*),v(t_*))$, giving
$\pir(P,M)\le f(t_*)<U(P,M)$ at every finite positive $P$.
For fixed $M$,~\eqref{eq:root} gives $t_*\to1/\sqrt M$ as $P\downarrow0$ and $t_*\to1/M$ as $P\to\infty$.
In the latter limit, the ratios of the corresponding logarithm arguments in~\eqref{eq:envelope} at $t_*$ and $t_0$ tend to one, proving $U(P,M)-f(t_*)\to0$.